\documentclass[reprint,aps,pre,amsmath,amssymb,superscriptaddress,nofootinbib]{revtex4-2}

\usepackage[T1]{fontenc}
\usepackage[utf8]{inputenc}
\usepackage{lmodern}
\usepackage{microtype}
\usepackage{mathtools}
\usepackage{amsthm}
\usepackage{graphicx}
\usepackage{booktabs}
\usepackage{enumitem}
\usepackage{bm}
\usepackage{xcolor}
\usepackage{tikz}
\usetikzlibrary{arrows.meta,positioning}
\usepackage[colorlinks=true,linkcolor=black,citecolor=black,urlcolor=blue]{hyperref}

\newtheorem{theorem}{Theorem}[section]
\newtheorem{lemma}[theorem]{Lemma}
\newtheorem{proposition}[theorem]{Proposition}
\newtheorem{corollary}[theorem]{Corollary}
\theoremstyle{definition}\newtheorem{definition}[theorem]{Definition}
\theoremstyle{remark}
\newcommand{\R}{\mathbb R}

\newcommand{\Q}{\mathbb Q}
\newcommand{\Z}{\mathbb Z}

\newcommand{\Rg}{\mathcal R_g}
\newcommand{\Tq}{\mathcal T_q}

\begin{document}
\title{General entropy characterization from uniform refinement at two scales with the aid of Agentic AI}
\author{Cl\'ecio R. Bom}
\affiliation{AI Lab for Physics - Centro Brasileiro de Pesquisas F\'isicas, Rio de Janeiro, Brazil}
\author{Pedro Bessa}
\affiliation{AI Lab for Physics - Centro Brasileiro de Pesquisas F\'isicas, Rio de Janeiro, Brazil}

\begin{abstract}
When independent systems have equally probable microstates, their state counts multiply and their Boltzmann entropies add. Strong composability extends the dependence on individual entropies to nonuniform distributions: the entropy of a product is determined by the two individual entropies. We show that this property follows from two uniform refinements at fixed sizes. For every finite input distribution, adjoining a uniform system with at least two states must yield an entropy that depends only on the input entropy.
Among trace-form functionals with continuous, endpoint-normalized
generators and entropy values unbounded above, this criterion
characterizes positive multiples of Boltzmann--Gibbs--Shannon entropy
and of Tsallis entropies with $0<q<1$. Both have generators whose slopes diverge at zero. Any two multiplicatively independent sizes suffice, whereas one fixed size is insufficient even under strict concavity. A direct consequence is the characterization of generalized entropies. Our results were derived with the aid of an agentic AI pipeline to investigate conjectures in
statistical physics. Starting from registered theorem and lemma
statements, its agents constructed a complete Lean proof of the
characterization without being given the manuscript proof. They
revised candidate proofs using Lean diagnostics and built on
verified lemmas, producing a proof that can be checked independently of the models that generated it.

\end{abstract}
\maketitle

\section{Introduction}
The entropy of a system provides a scalar description of a given probability distribution and a means of comparing statistical states. Its use in statistical mechanics and information theory combines an inference problem, the assignment of probabilities from macroscopic constraints or its macrophysics, with a structural problem, the behavior of entropy under changes of the underlying state space or microphysics \cite{shannon1948,jaynes1957,tsallis1988}. The assumption of independent composition is a particularly direct structural requirement. Independent composition demands that if $p$ and $r$ are probability vectors describing two independent systems, then the joint entropy satisfies
\begin{equation}\label{eq:strong}
 S(p\otimes r)=\Phi(S(p),S(r)),\qquad (p\otimes r)_{ij}=p_i r_j,
\end{equation}
where $\Phi$ a scalar function. Such assumption permits the entropy of the product system to be obtained from the individual entropies, and no prior assumption is made on the functional form of $S$ or the scalar function.

The connection between the composability property of a system's entropy and thermodynamic consistency has motivated several characterization results of generalized entropies \cite{hotta1999,abe2001,tempesta2016}. The trace-form functional $S_g(p)=\sum_i g(p_i)$, physically motivated from the ensemble formalism in statistical mechanics, under weak composability, necessarily gives the Boltzmann-Gibbs and Tsallis family of entropies, providing the standard additive and pseudoadditive solutions for entropy functionals. A first work in this direction by Petersen derives a bilinear composition law on the scalar function $\Phi$ by imposing analyticity and convexity on the generator $g$, using the opposite sign convention for the trace \cite{petersen2007}, demonstrating that the Tsallis family, including the Boltzmann form, is the only trace-form functional. More recently, the Enciso-Tempesta theorem established uniqueness and full characterization of the Tsallis and Boltzmann-Gibbs families of entropy from the requirement of composability \cite{enciso2017}, under the assumption of differentiability of the generators and continuity of the function $\Phi$. This research program, aiming to fully characterize the functional form of entropies under ever weaker hypothesis aims to find sufficient and necessary conditions for entropies to be of the Tsallis and Boltzmann-Gibbs families. 

In this work we assume a weaker form of the composability assumption, for independent uniform systems. For $u_n=(1/n,\ldots,1/n)$, the tensor product map $p\mapsto p\otimes u_n$ replaces each state of probability $p_i$ by $n$ equiprobable substates of probability $p_i/n$. Given such product, one may require that there exists a scalar function $T_n$ such that
\begin{equation}\label{eq:introprobe}
 n\sum_i g(p_i/n)=T_n\!\left(\sum_i g(p_i)\right),
\end{equation}
for $n\in\mathbb N$ and every finite vector $p$. We call such function a response function of size $n$. Such requirement tests whether the trace-form entropy alone is needed to fully characterize the information change when refining a probability vector by its tensor product with a uniform system, also called a refinement of the vector, and $T_n$ is not prescribed. For continuous generators with $g(0)=g(1)=0$ and $S_g$ unbounded above, it suffices to require this dependence at two fixed sizes $b,c\geq 2$ with $\log b/\log c\notin\mathbb Q$. Theorem~\ref{thm:main} characterizes the solutions as positive multiples of Boltzmann--Gibbs entropy and of Tsallis entropies with $0<q<1$. It also determines the unique composition law on the attained entropy range. No differentiability, concavity, or regularity of the response maps is assumed.




Our proof relies on two techniques. First, the unboundedness of the entropy functional allows independent finite subdivisions of two positive probabilities whose entropy contributions range over complete half-lines through partitions. A comparison of four different refinements forces each $T_n$ to be affine. Second, the tensor product and corresponding uniform refinement of the probability vectors can be written as affine translations on a logarithmic scale. The generators of such translations form a group structure which is dense in $\mathbb R$, and  we use such property to eliminate periodic freedom and obtain a logarithm or a power as the functional form of the entropy generators.
If uniform-probe dependence is imposed at only one size $b$, the resulting
scaling equation still permits a nonconstant periodic factor in $\log_b x$.
This log-periodic freedom is characteristic of discrete scale invariance
\cite{sornette1998}. We construct generators of this type that are positive
and strictly concave, showing that one probe size is insufficient and that
two incommensurate probe sizes are necessary for the characterization of the generators. 

Earlier trace-form classifications assumed composition on arbitrary independent products and stronger regularity of the generator \cite{petersen2007,enciso2017}. In particular, a finite derivative at zero and $g(0)=0$ bound $g(x)/x$ above, and therefore bound $S_g$ uniformly over the finite simplices. Our theorem treats the complementary unbounded regime under continuity. A related local result derives $s+t+\alpha st$ from composability in a neighborhood, with an absolutely continuous generator and a $C^1$ composition law \cite[Proposition~4]{enciso2017}. Our argument instead derives the scale equations from two uniform responses whose form is initially unknown.


To further detail the relation of this work to previous literature, we show previous works in the same direction and the hypotheses assumed in each work to obtain a classification of the entropy functionals in table \ref{tab:prior}.  Generalized Shannon--Khinchin characterizations prescribe a refinement or conditional-additivity structure, rather than deriving an unspecified response from two uniform additions \cite{suyari2004}. Their normalization assumptions are more subtle, and stronger differentiability assumptions in the parameter normalization are required \cite{ilic2012}. Hanel--Thurner classify asymptotic scaling under their entropy axioms and regularity of scaling limits \cite{hanel2011}. Such an asymptotic equivalence class does not fix the generator pointwise on $[0,1]$. Our endpoint-rigidity corollary makes this distinction explicit: with the two composition identities, a perturbation smaller than the leading power must vanish everywhere. Statistical identification from informative observations is a separate inference problem \cite{somazzi2025} and our hypotheses specifies an operation on every distribution, including nonuniform inputs.

\begin{table*}[t]
\centering\small
\caption{Comparison with selected works on functional form characterization results. The entries describe different hypotheses, not a ranking of the cited work.}
\label{tab:prior}
\begin{tabular}{@{}p{.18\textwidth}p{.36\textwidth}p{.36\textwidth}@{}}\toprule
Work & Assumptions & Distinction of the main theorem\\\midrule
Petersen \cite{petersen2007} & Full composability; analytic, strictly convex generator in the opposite trace sign convention. & Continuity and two fixed uniform sizes suffice in the unbounded regime; no concavity assumption. \\
Enciso--Tempesta \cite{enciso2017} & Full composability, $C^2$ interior and $C^1$ endpoint regularity of the generator, and a $C^1$ law in Theorem~1. Proposition~4 derives the local law for an absolutely continuous generator and a $C^1$ composition law. & Global characterization in the unbounded regime from continuity and two uniform responses. \\
Nath--Singh \cite{nath2006} & Multiplicative sum-form identities postulated for pairs of probability vectors in fixed simplices. & Pointwise scaling identities derived from the two uniform responses.\\
Hanel--Thurner \cite{hanel2011} & Khinchin axioms and asymptotic scaling limits for the generators. & Full characterization of the generators from the theorem's hypothesis.\\
\bottomrule
\end{tabular}
\end{table*}

The use of Artificial Intelligence (AI) assisted scientific discovery to help with the derivation of the main results provides another motivation and context for this work. Among state of the art results using AI-assisted scientific discovery we list automated quantum-experiment design \cite{krenn2016}, physics-inspired symbolic regression \cite{udrescu2020} and extraction of symbolic relations from learned models \cite{cranmer2020} as examples that address different parts of the discovery process. Research program search and neural theorem proving connect proposal generation to external, professional human evaluation \cite{romeraparedes2024,lample2022,trinh2024}. The main problem of this work is one of universal characterization of a function: simply finding a plausible formula or fitting finitely many distributions to the entropy functional cannot establish the result. The research environment used for hypothesis exploration must therefore support changes of assumptions, counterexample construction and proof obligations whose logical scope is explicit.

AI contributions to analytic problems in theoretical physics already include a Potts-model solution developed from an AI-solved special case \cite{yin2025}, a gluon-amplitude formula conjectured and proved by models and subsequently checked analytically \cite{guevara2026}, and recent studies of cosmic-string integrals and water-wave amplitudes \cite{brenner2026,zhou2026}. These works differ in the amount of human intervention required and the strength of their verification. In particular, the cosmic-string study describes an interactive refinement stage after automated search. Human guidance is therefore compatible with a substantive AI contribution, although it must not be described as intervention-free autonomy of the AI system.

In our work the AI contribution is constructed for mathematical derivation and critical revision, accompanied by a code-based programme that explores the theorem's assumptions. We describe this programme through its implemented state transitions, admissibility checks, candidate tests and proof-submission interface. Its autonomous campaigns did not produce the main theorem, the final result is due to interactive AI-assisted work. This paper presents the resulting mathematical contribution together with an auditable case study of the method, rather than inferring novelty from the use of AI itself.

The work is structured as follows: First we describe the AI-assisted discovery structure and pipeline, and how it was used to aid with the main results of the work in section~\ref{sec:method}. In section ~\ref{sec:} In section ~\ref{sec:theorem} we introduce the main definitions and state the main theorem. In section ~\ref{sec:lemmas} we establish lemmas used in the main theorem proof, and in ~\ref{sec:proof} we give the full proof of the main theorem by following a sequence of steps. In ~\ref{sec:boundary} we construct a periodic family of generators that do not satisfy the full two integer uniform probe dependence hypothesis. We also further detail the necessity of assuming the hypothesis for the main theorem by constructing generators that violate the theorem's main assumptions. In section~\ref{sec:generalized_entropies} we characterize the functional form of generalized entropies as defined by Enciso-Tempesta that follow from the main theorem, with the Rényi entropy functional as a special case. The discussions and conclusions can be found in section ~\ref{sec:discussion}.

\section{AI driven Theorem formalization}\label{sec:method}
We build an agentic pipeline driven by large language model (LLM)
reasoning to construct a complete Lean proof of the two-scale entropy
characterization. 
The authors developed the
analytic argument. We use an interactive work with AI assistants, directed and reviewed by the authors, developed the classification argument and its corrections. The decisive mathematical steps were to replace a differentiation argument by independent probability refinements, to extract pointwise scaling identities from scalar composition, and to recognize that two incommensurate scales remove the freedom left by one scale. Interactive auditing also identified the necessity of continuity at zero and the log-periodic counterexamples. This is AI-assisted mathematical development, whereas the research problem, mathematical interpretation and acceptance of the final statement remained under author responsibility.

The autonomous agentic pipeline built operated on two modes. Its exploratory mode represented a conjecture by a function class, active assumptions, a conclusion and unresolved obligations. It could propose revisions, search candidate counterexamples and submit auxiliary proofs. Its later formalization mode held the statements fixed and searched for Lean proof terms. 

\begin{figure*}[t]
  \centering
  \IfFileExists{figures/agentic_proof_workflow.pdf}{%
    \includegraphics[width=\textwidth]{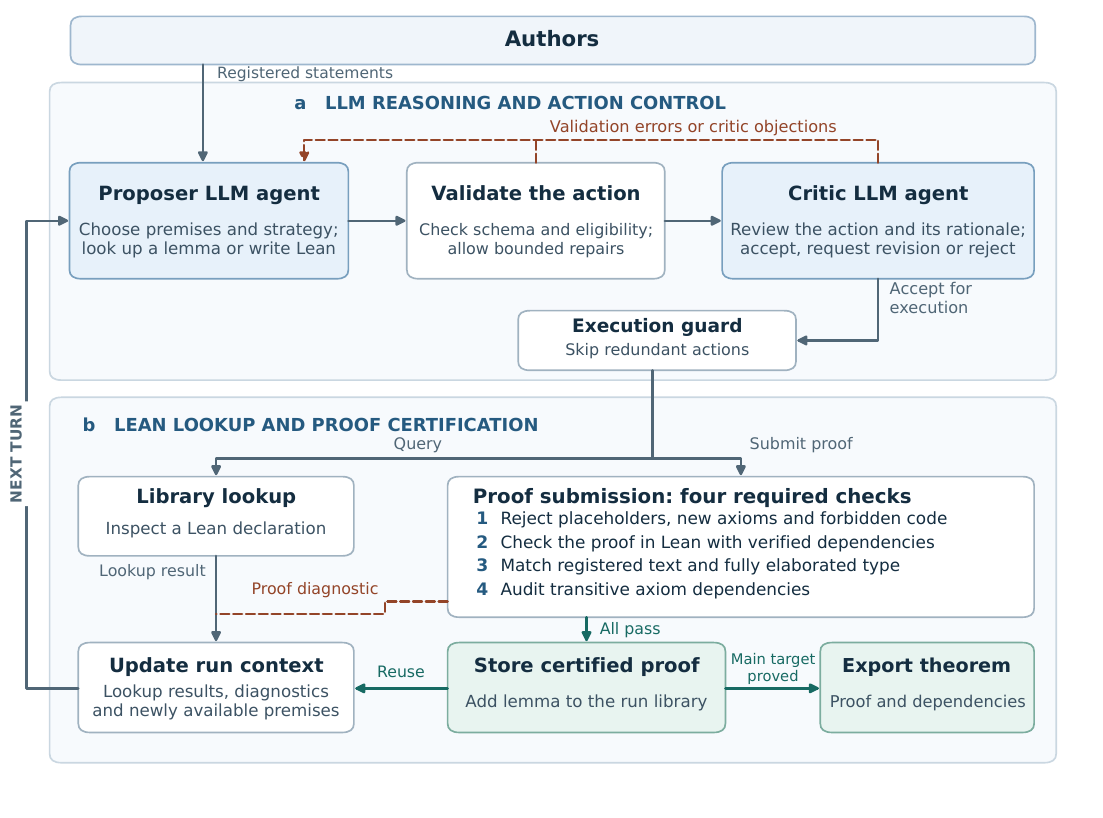}%
  }{%
    \fbox{\rule{0pt}{2cm}\rule{.96\textwidth}{0pt}}%
  }
  \caption{
\textbf{(a) Reasoning and action selection.} The authors register the
theorem and its supporting lemmas as Lean statements. The proposer
uses the current target, available lemmas and earlier feedback to
choose a proof strategy and either request a library lookup or submit
a candidate Lean proof. The pipeline checks the action's format and
admissibility before a separate LLM critic reviews the proposal and
its rationale. Only approved, nonredundant actions proceed to execution.
\textbf{(b) Lookup and proof certification.} A lookup returns information
about a Lean declaration. A proof submission must pass four checks:
screening for placeholders, new axioms and forbidden code; verification
in Lean with checked dependencies; comparison of both the statement
text and its fully elaborated type with the registered target; and an
audit of transitive axiom dependencies. Lookup results and diagnostics
inform the next turn. Only a proof that passes all four checks enters
the run's library, where it can support later submissions. Once the
main target is certified, the theorem is exported with its checked
dependencies.}
  \label{fig:ai_workflow}
\end{figure*}

For the formalization campaigns, the authors fixed the theorem and registered 22 Lean statements for it and its supporting lemmas. The statements gave the agents a mathematical decomposition of the problem and the reference analytic proofs were withheld. The agents constructed the
formal derivations, selecting premises and revising submissions in
response to feedback from Lean (Fig.~\ref{fig:ai_workflow}).
At each step, the pipeline supplied a language model with the goal,
the names and statements of available lemmas, and feedback from
previous attempts. The model could look up a lemma or submit a
candidate proof. A second call to the same model (\texttt{gpt-6.1-sol},
\texttt{flex} service tier) screened the proposed action. The pipeline
accepted a proof only when Lean checked it, the statement matched the
registered target exactly, and the proof relied only on permitted
axioms. A proof of a weakened claim therefore did not count toward the
original target.

Model-assisted proof search and premise retrieval have precedents in
Lean. For instance, Lean Copilot uses language models for premise selection and proof search \cite{leancopilot2025}. Prover Agent combines Lean feedback with auxiliary lemma generation \cite{baba2025proveragent}, and
OProver uses feedback and retrieval to revise whole proofs
\cite{ma2026oprover}. Like LeanAgent, our system builds a library
over successive runs; here the model weights remain fixed
\cite{leanagent2025}. AI-assisted derivation of scattering amplitudes
and formalization of plasma equilibria provide precedents in
theoretical physics \cite{guevara2026,ilin2026}. Here we use the
accumulation of verified lemmas to construct the full derivation of a
statistical-mechanics theorem from a fixed set of statements. This
case study establishes that derivation; it does not compare the
pipeline's efficiency with other provers.

\subsection{Reasoning and action selection}

One step in the two-scale characterization is to prove that the subgroup
generated by the two logarithmic shifts is dense. In one pilot run, the
authors supplied this statement as the starting goal and withheld its
reference proof. The formal derivation was left to the search. As shown
in Fig.~\ref{fig:ai_workflow}(a), the proposer can pursue such a goal by
requesting a lookup or submitting a candidate Lean proof. A lookup lets
it check whether a Mathlib declaration exists and inspect the type that
Lean assigns to it. A submission tests whether the selected premises and
proof steps suffice for the target. A failed submission can therefore
inform the next attempt by identifying an unresolved goal or an
inapplicable lemma.

The registry of target statements $\mathcal G$ is fixed throughout a
run. At turn $k$, the proposer receives the starting goal and relevant
registered statements, together with the names and types of certified
lemmas in $\mathcal L_k$, recent proof attempts and diagnostics in
$W_k$, and the remaining budgets $B_k$. These inputs serve different
purposes. The certified library supplies premises that the model can
invoke by name; the workspace lets it inspect and revise its own earlier
code. The seed proofs are omitted from the prompt and included in the
Lean file that checks the submission. The workspace can retain excerpts
from up to three recent submissions that compiled, plus the latest
failed attempt and its diagnostics, under a joint limit of
24,000 characters. A submission can remain useful in this workspace
even if it compiled without certifying a registered target.

The proposer returns a structured request with the proposed operation
and its payload: a Lean query or the source of a candidate proof. The
runner allows up to two repair attempts for malformed output and a
separate allowance of up to two repairs for a well-formed request that
violates the action constraints. A request that remains inadmissible
is not executed. A separate LLM call then evaluates each admissible
proposal in context. The critic can approve it for execution or raise
objections that inform a later turn. Both roles used
\texttt{gpt-6.1-sol} in the reported
campaigns. Before execution, the runner also checks whether the action
has already been tried without intervening evidence that would justify
repeating it.

Figure~\ref{fig:ai_workflow}(b) shows what happens after an action is
executed. A lookup or a diagnostic supplies information for a later
proposal. A proof that passes certification changes what the agents
can use in subsequent derivations: the pipeline adds the proved
statement to $\mathcal L_k$. The critic's approval governs execution;
only the formal checks can certify the proof.

A certified lemma becomes a premise for later submissions. Admission
therefore requires more than successful compilation: the pipeline must
establish that the submission proves the registered statement and uses
only permitted axioms. For example, a Lean proof of the two-scale
characterization that assumes differentiability of the entropy generator
could be valid on its own terms while leaving the registered theorem for
continuous generators unproved.

The certification branch in Fig.~\ref{fig:ai_workflow}(b) enforces four
conditions. First, a source filter screens for proof placeholders,
declarations of new axioms, and other disallowed constructs. Second,
Lean checks the submitted proof in the environment formed by the
current certified library and its imports. Third, the pipeline compares
the declaration text with the registered statement and also compares
the fully elaborated type, printed with \texttt{pp.all}, against the
registered type elaborated in a separate reference environment. The
second comparison matters because surrounding declarations can change
the meaning of otherwise identical source text. Fourth, the pipeline checks which axioms the proof depends on,
including those inherited through the lemmas it uses. It accepts only
the permitted axioms listed in the verification protocol. This check
rejects a submission that depends on an unfinished proof, even if the
submitted code itself contains no placeholder.

For a candidate proof $\pi_k$ of a registered statement $G$, the
certified library is updated by
\[
\mathcal L_{k+1}=
\begin{cases}
\mathcal L_k\cup\{(G,\pi_k)\},
 & \substack{\text{if all four conditions}\\\text{are met}},\\
\mathcal L_k, & \text{otherwise}.
\end{cases}
\]
This rule separates progress on a proof attempt from closure of a
proof obligation. A diagnostic can guide the next revision, and a
compiled auxiliary lemma that does not match a registered target can
remain useful in the working context. Neither closes the target.
Once a proof is admitted, its declaration name and type are made
available to the proposer, and its proof source is included in the
Lean environment for subsequent submissions. The agents can thus build
on an established lemma without having to derive it again.

Each run starts from its own copy of the stage's seed library.
Certificates obtained in one run are available to that run immediately,
but do not enter the working libraries of other runs in the same
stage. Between stages, the operator re-verifies the accepted proofs
before incorporating them into the next seed library. This gives
later stages a larger set of checked premises and preserves a record
of which premises were available when each proof was produced.

\subsection{Formalization campaign and reproducibility}
\label{app:lean}\label{app:reproduction}
The initial campaign certified ten targets without proving the
characterization.
Table~\ref{tab:formal_campaign} tracks the closure of 22 registered
targets across three phases. The initial campaign left the main
theorem open and exposed a problem in the search: after context
truncation, an agent could keep requesting library lookups after its
budget was exhausted. For the restart, the runner kept the remaining
lookup budget visible and assigned each run an open starting goal,
while allowing it to pursue other targets. The mathematical statements
were unchanged.

\begin{table*}[t]
\centering\small
\caption{\textbf{Progress of the formalization campaigns.}
Turn limits are per run. The last column counts each registered
target once, even if several runs certified it.}
\label{tab:formal_campaign}
\begin{tabular}{@{}p{.16\textwidth}p{.07\textwidth}p{.10\textwidth}p{.51\textwidth}p{.09\textwidth}@{}}
\toprule
Stage & Runs & Turn limit & Starting conditions and outcome & \shortstack{Targets\\closed}\\
\midrule
Initial campaign & $12+4$ & 30 & Two successive stages; lookup limit of 8 per run. The main theorem remained open. & 10/22\\
Restart pilot & 3 & 20 & 34 seed entries; 12 lookups per run; 60,000-character prompt limit. & 14/22\\
Final restart stage & 8 & 40 & 38 seed entries; 12 lookups per run; 90,000-character prompt limit. 294 turns completed; two runs stopped after provider rate limits. & 22/22\\
\bottomrule
\end{tabular}
\end{table*}

The exported proof shows how results from one phase became premises
in the next. A pilot run assigned to prove density of the subgroup
generated by the two logarithmic shifts also certified the zero-offset
and additive-shift lemmas. In the exported proof, the classification
of the two affine shifts uses the additive-shift lemma in one branch
and combines the zero-offset lemma with exponential rigidity in the
other. This classification feeds the forward entropy theorem,
including parameter uniqueness; the final declaration joins it with
the converse. The 2,953-line export contains 38 certificate blocks
from the seed library and seven certified in the exporting run.

Three final-stage runs certified the main theorem. Their theorem files
compiled separately, and all 50 accepted submissions from the restart,
including multiple proofs of some targets, passed rechecking. The
archive exports the earliest main-theorem certificate. These counts
describe a staged search with specified starting goals and seed
libraries; they do not estimate the probability of proving a new
theorem.
The exported declaration\footnote{\texttt{proposed\_two\_scale\_characterization}  in \texttt{TwoScale\_Autonomous.lean}} proves Theorem~\ref{thm:main} for
continuous, normalized generators whose trace sum is unbounded above
over finite probability vectors. It covers all finite simplex
dimensions and every pair of integer probe sizes with irrational
logarithmic ratio. The converse establishes the refinement property
for every uniform size $n\geq 1$ and the unique strong composition law
on the attained entropy range. The injective outer-map extension
(Theorem~\ref{thm:generalized}), the one-scale and commensurate-scale
counterexamples, the endpoint perturbation corollary, and the
finite-observation obstruction are proved analytically in the
manuscript and are outside the formal certificate.

We provide the full pipeline \footnote{\url{https://iadev.cbpf.br/debom/agentic-entropy-theorems}} code, campaign protocols,
Lean proof and verification instructions.  
Rerunning the search requires the registered targets, starting goals,
seed library for each phase and the launch settings in the campaign
protocol. The final restart used at most six concurrent runs, a
60,000-character limit per submitted source file and a 900-second
Lean compilation timeout. The runner did not set temperature, top-$p$,
a random seed, reasoning effort or an output-token limit; these
settings were left to the provider. Reconstructing the historical
search also requires the original runner revision and the saved model
requests, responses and Lean diagnostics. A release manifest does not
substitute for those records or the seed files, and a fresh run may
find a different proof. An audit of 680 saved restart prompts found
no matching eight-word passage from the withheld prose proofs. This
checks for literal overlap with those proofs; the registered
statements and seed lemmas still supplied mathematical guidance.

\section{Main Theorem Statement}\label{sec:theorem}\label{sec:}
For an integer $N\geq1$ let
\[
 \Delta_N=\{(p_1,\ldots,p_N)\in[0,1]^N:\ \sum_{i=1}^N p_i=1\}.
\]
We call $\Delta_N$ the $N$-probability simplex and $\Delta = \bigcup_i^\infty\Delta_i$ denotes the probability simplex with elements finite probability vectors of arbitrary length. For a function $g$ we define the entropy functional with generator $g$ $S_g$ and the attainable range $\mathcal{R}_g$ as

\begin{equation}
    S_g(p)= \sum_i g(p_i),\quad \Rg=S_g(\Delta),
\end{equation}
respectively. Given a uniform distribution of lenght $n$ 

\begin{equation}
    u_n=(1/n,\ldots,1/n),
\end{equation}

we define its corresponding refinement generator

\begin{equation}
    H_n=n g(1/n).
\end{equation}

The condition $g(0)=0$ asserts that adding a $0$ outcome coordinate to a probability vector leaves the entropy functional unchanged. A deterministic vector has entropy zero when $g(1)=0$. At $x=0$, expressions $x\log x$ and $x^q$ for $q>0$ are interpreted by their continuous extension.

\begin{definition}[Uniform-probe dependence]\label{def:probe}
For an integer $n\geq2$, $S_g$ has uniform-probe dependence at size $n$ if there exists a map $T_n:\Rg\to\R$ satisfying
\begin{equation}\label{eq:probe}
 n\sum_i g(p_i/n)=T_n\!\left(\sum_i g(p_i)\right)\qquad(p\in\Delta).
\end{equation}
No regularity of $T_n$ is assumed. Equivalently, equal input entropies imply equal entropies after composition with $u_n$, including inputs of different lengths.
\end{definition}

The map is unique on $\Rg$ and takes its values in $\Rg$. Neither a definition nor an extension outside the attainable range is required.

\begin{theorem}[Two-scale characterization]\label{thm:main}
Let $g\in C([0,1],\R)$, with $g(0)=g(1)=0$. Assume that $S_g$ is unbounded above over $\Delta$. Let $b,c\geq2$ be integers with $\log b/\log c\notin\Q$. If uniform-probe dependence holds for $b$ and $c$, there are unique $q\in(0,1]$ and $\beta>0$ such that
\begin{equation}\label{eq:family}
\begin{aligned}
g(x)&=\beta\Tq(x),\\
\Tq(x)&=\begin{cases}
\dfrac{x^q-x}{1-q},&0<q<1,\\[3pt]
-x\log x,&q=1.
\end{cases}
\end{aligned}
\end{equation}
Conversely every generator in Eq.~\eqref{eq:family} satisfies the hypotheses for every such pair. Its range is $\Rg=[0,\infty)$, and it is strongly composable with the uniquely determined law
\begin{equation}\label{eq:law}
 \begin{aligned}
 \Phi(s,t)&=s+t+\lambda st,\\
 \lambda&=\frac{1-q}{\beta}\geq0,
 \qquad s,t\geq0.
 \end{aligned}
\end{equation}
\end{theorem}

\begin{corollary}[Strong composability]\label{cor:strong}
If $g$ is continuous on $[0,1]$, normalized at both endpoints, and
\begin{equation}\label{eq:limsup}
 \limsup_{x\downarrow0}\frac{g(x)}x=+\infty,
\end{equation}
then strong composability with an unrestricted law is equivalent to Eq.~\eqref{eq:family}.
\end{corollary}

The equivalence between Eq.~\eqref{eq:limsup} and unboundedness is proven in lemma~\ref{lem:ray}. Unboundedness concerns refining the system, and continuity always bounds $S_g$ on any fixed simplex. In section~\ref{sec:boundary} we construct a specific generator that violates the endpoint conditions of the main theorem. 

\section{Main Lemmas}\label{sec:lemmas}

\subsection{Continuity and unboundedness}
In this section we give a standard topological argument using only compactness and continuity of the generators to demonstrate continuity of the function $T_n$ on the attainable range $\Rg$. 

\begin{lemma}[Continuity on the attained range]\label{lem:cont}
Suppose $g$ is continuous and $g(0)=0$. If Eq.~\eqref{eq:probe} holds, then $T_n$ is continuous on $\Rg$ with its relative topology.
\end{lemma}
\begin{proof}
Set $I_N=S_g(\Delta_N)$. The simplex is compact, and a segment between any two of its points stays in the simplex. Consequently $I_N$ is a compact interval: $S_g$ attains its minimum and maximum, and continuity along a segment fills the values between them. Zero padding gives $I_N\subseteq I_{N+1}$.

On $\Delta_N$ both $S_g$ and $V_n(p)=n\sum_i g(p_i/n)$ are continuous. To prove continuity of $T_n|_{I_N}$, take $s_k\to s$ in $I_N$ and choose $p^{(k)}\in\Delta_N$ with $S_g(p^{(k)})=s_k$. If $T_n(s_k)$ did not converge to $T_n(s)$, a subsequence would stay a fixed positive distance away. Compactness supplies a convergent further subsequence $p^{(k_j)}\to p_*$. Then
\[
 S_g(p_*)=s,\qquad T_n(s_{k_j})=V_n(p^{(k_j)})\longrightarrow V_n(p_*)=T_n(s),
\]
a contradiction.

Now fix $s\in R_g$. We claim that there exist $N$ and an open interval $U\subset\mathbb R$, with $s\in U$, such that

\[ U\cap R_g\subseteq I_N. \]

First suppose there are attainable values $a,b\in \Rg$ with $a<s<b$. Choose dimensions $N_a,N_b$ realizing $a\in I_{N_a}$ and $b\in I_{N_b}$, and let $N=\max\{N_a,N_b\}$. From the property of invariance under refinement, $a,b\in I_N$. Since $I_N$ is an interval, $[a,b]\subseteq I_N$. Therefore, with $U=(a,b)$,
\[
U\cap R_g\subseteq(a,b)\subseteq I_N.
\]
Now suppose that $s$ is the minimum of $R_g$ and that some $b>s$ belongs to $R_g$. Choose $N$ large enough that $s,b\in I_N$. Then $[s,b]\subseteq I_N$. For any $\eta>0$, take $U=(s-\eta,b)$. Since $R_g$ contains no value below $s$,
\[
U\cap R_g\subseteq[s,b)\subseteq I_N.
\]
The case in which $s$ is the maximum of $R_g$ is symmetric. If no attainable value lies on either side of $s$, then $R_g=\{s\}$, and continuity is immediate.

Finally, let $\varepsilon>0$. Since $T_n|_{I_N}$ is continuous at $s$, there is an ambient open neighborhood $W$ of $s$ such that
\[
t\in W\cap I_N
\quad\Longrightarrow\quad
|T_n(t)-T_n(s)|<\varepsilon.
\]
But
\[(U\cap W)\cap R_g\subseteq W\cap I_N.\]
Thus $U\cap W$ is an ambient neighborhood $T_n$ is continuous at $s$ in the relative topology of $\Rg$. Since $s$ was arbitrary, $T_n$ is continuous on $\Rg$.

\end{proof}

\subsection{Refinement covers the real half-line}
The lemma proved in this section shows that, for any probability vector $p$ with entropy $L$ and any prescribed value $s\geq L$, there exists a finite refinement of $p$ whose entropy is exactly $s$. Thus, under the stated assumptions, a suitable refinement can increase the entropy by any prescribed nonnegative amount. It also establishes the equivalence between unboundedness and equation~\eqref{eq:limsup}. Once again continuity and compactness are the main topological arguments used, along with the Intermediate Value Theorem.

\begin{lemma}[Unboundedness and refinement]\label{lem:ray}
For a continuous normalized generator, unboundedness above is equivalent to Eq.~\eqref{eq:limsup}. Under either condition, for every $d\in(0,1]$ and every $V\geq g(d)$ there are finitely many nonnegative $d_j$ such that
\begin{equation}\label{eq:partition}
 \sum_j d_j=d,\qquad \sum_j g(d_j)=V.
\end{equation}
\end{lemma}
\begin{proof}

Suppose that $g(x)/x$ is bounded above on $(0,\delta)$. Independently, the function $x\mapsto g(x)/x$ is continuous on the compact interval $[\delta,1]$, so it is bounded above there. Combining the two bounds, $g(x)/x$ is bounded above on $(0,1]$. There is therefore a constant $C$ such that $g(x)\leq Cx$ on $[0,1]$, and $S_g(p)\leq C$. The contrapositive proves Eq.~\eqref{eq:limsup} from unboundedness.

We explicitly construct a partition $d_j$ satisfying Eq.~\eqref{eq:partition}. Let $M=\max_{[0,1]}|g|$ and $B=\max\{V,0\}+M+1$. By Eq.~\eqref{eq:limsup}, choose $0<y<d/2$ with $g(y)/y>2B/d$. Set
\[
 m=\lfloor d/y\rfloor\geq1,\qquad r=d-my\in[0,y).
\]
Since $my=d-r>d/2$, the partition $(r,y,\ldots,y)$ satisfies
\[
 g(r)+m g(y)\geq-M+(my)\frac{g(y)}y>-M+B>V.
\]
For this fixed positive integer $m$, the function
\[
 A(t)=g(td)+m g((1-t)d/m),\qquad 0\leq t\leq1,
\]
is continuous. It has $A(1)=g(d)$ and $A(r/d)=g(r)+m g(y)>V$. The intermediate value theorem gives $t_*$ between $r/d$ and $1$ with $A(t_*)=V$. The entries $t_*d$ and $m$ copies of $(1-t_*)d/m$ form a partition satisfying Eq.~\eqref{eq:partition}. For $d=1$, all $V\geq0$ are attained, proving unboundedness in the other direction.
\end{proof}

For any distribution $p$ of entropy $L$ and any positive coordinate $d$, replacing it by a partition with contribution $g(d)+(s-L)$ realizes every $s\geq L$. In particular,
\begin{equation}\label{eq:rays}
 [L,\infty)\subseteq\Rg\quad(L\in\Rg),\qquad [0,\infty)\subseteq\Rg,
\end{equation}
that is, the whole positive half-line is in the attainable range.

\subsection{Uniform-probe is an affine map}

The following lemma establishes that the uniform probe function $T_n$ is affine over the attainable range $\Rg$. This is a crucial step in demonstrating the main theorem: affinity of this map directly constraints the form of the generators. The proof relies on Cauchy's functional theorem on additive functions \cite{Kuczma2009} and the previous lemma.

\begin{lemma}[Affine response]\label{lemma:affine}
Under the generator and unboundedness assumptions of Theorem~\ref{thm:main}, each available probe has a real constant $a_n$ with
\begin{equation}\label{eq:affine}
 T_n(s)=a_n s+H_n\qquad(s\in\Rg).
\end{equation}
\end{lemma}
\begin{proof}
Choose a distribution with two positive coordinates $d,e$ and remaining entries $w_i$. Write $L=g(d)+g(e)+\sum_i g(w_i)$. For arbitrary $x,y\geq0$, Lemma~\ref{lem:ray} gives partitions $A=(d_j)$ and $B=(e_j)$ of $d,e$ with contributions $g(d)+x$ and $g(e)+y$. Define
\begin{gather*}
 D_n=n g(d/n),\qquad E_n=n g(e/n),\\
 C_n=n\sum_i g(w_i/n),\\
 A_n=n\sum_j g(d_j/n),\qquad
 B_n=n\sum_j g(e_j/n).
\end{gather*}
By applying the uniform probe assumption to the original and the three refined distributions shown in Table~\ref{tab:rectangle} and
\begin{table}[ht]
\centering
\caption{Independent refinements and their exact transformed contributions.}\label{tab:rectangle}
\begin{tabular}{@{}lll@{}}\toprule
Refined coordinates & Initial entropy & Entropy after the probe\\\midrule
Neither & $L$ & $D_n+E_n+C_n$\\
Only $d$ & $L+x$ & $A_n+E_n+C_n$\\
Only $e$ & $L+y$ & $D_n+B_n+C_n$\\
Both & $L+x+y$ & $A_n+B_n+C_n$\\\bottomrule
\end{tabular}
\end{table}
subtracting the middle two rows from the sum of the first and last one after applying the map we obtain
\begin{equation}\label{eq:rectangle}
 T_n(L+x+y)-T_n(L+x)-T_n(L+y)+T_n(L)=0.
\end{equation}

The function $f_L(t)=T_n(L+t)-T_n(L)$ is continuous, and
\begin{equation}
    f_L(x+y)=f_L(x)+f_L(y),\qquad x,y\geq 0.
\end{equation}
and therefore linear on $[0,\infty)$. A standard functional theorem due to Cauchy then gives that $f_L$ must be affine

\begin{equation}
    f_L(t) = a_{n,L}t, \quad t\in[0,\infty).
\end{equation}

By setting $s=L+t$ can write $T_n(s)=a_{n,L}s+b_{n,L}$
for every $s\in[L,\infty)$, where $b_{n,L}:=T_n(L)-a_{n,L}L$.
Thus each admissible base entropy value gives an affine formula for the
response function on the corresponding entropy interval $[L,\infty)$. Let $L\quad\text{and}\quad L'$ be two such entropy values. Their rays overlap on $
[L,\infty)\cap[L',\infty) =[\max\{L,L'\},\infty)$. By setting
$M:=\max\{L,L'\}$, both the affine formulas are valid at the two distinct points$M\quad\text{and}\quad M+1$, and evaluating the formulas at these points gives
\[
a_{n,L}M+b_{n,L}
=a_{n,L'}M+b_{n,L'}
\]
and
\[
a_{n,L}(M+1)+b_{n,L}
=a_{n,L'}(M+1)+b_{n,L'}.
\]
By straightforward subtraction and substitution in the formulas we obtain $a_{n,L}=a_{n,L'}$ $b_{n,L} = b_{n,L'}$, and thus the slope and intercept are independent of the base original entropy value. We then find that

\begin{equation}
    T_n(s)=a_ns+b_n.
\end{equation}

for every entropy value represented by a nondeterministic probability vector.
To show that $b_n = H_n$, first note that for every entropy value represented by a deterministic probability
vector one has $S_g(1,0,\ldots,0)=g(1)=0$.
Consider the nondeterministic vectors
\[
p_\varepsilon=(1-\varepsilon,\varepsilon),
\qquad 0<\varepsilon<1.
\]

Their entropy values are
\[
L_\varepsilon
:=S_g(p_\varepsilon)
=g(1-\varepsilon)+g(\varepsilon).
\]
By continuity of the generator and the endpoint normalization,
\[
L_\varepsilon
\longrightarrow g(1)+g(0)=0
\qquad\text{as }\varepsilon\downarrow0.
\]
Since each vector is nondeterministic, the common affine formula gives
\[
T_n(L_\varepsilon)=a_nL_\varepsilon+b_n.
\]
Lemma~\ref{lem:cont} states that the response function is continuous on its
attained range with the relative topology. Passing to the limit therefore
gives
\[
T_n(0)=b_n.
\]

Finally, applying the probe law to the deterministic vector gives
\[
T_n(0)
=S_g((1)\otimes u_n)
=S_g(u_n)
=n g(1/n)
=H_n,
\]
and we obtain the desired relation
\[
T_n(s)=a_ns+H_n
\qquad\text{for every }s\in\mathcal R_g.
\]

\end{proof}

\begin{lemma}[Pointwise scaling]\label{lem:pointwise}
For a given $n$,
\begin{equation}\label{eq:scaling}
 n g(x/n)=a_n g(x)+H_n x,\qquad 0\leq x\leq1.
\end{equation}
\end{lemma}
\begin{proof}
Let $\psi(x)=n g(x/n)-a_n g(x)$. Equations~\eqref{eq:probe} and \eqref{eq:affine} imply $\sum_i\psi(p_i)=H_n$ on every finite simplex. Compare $(x,y,1-x-y)$ with $(x+y,1-x-y)$ to obtain
\[
 \psi(x+y)=\psi(x)+\psi(y)\quad(x,y\geq0,\ x+y\leq1).
\]
The function is continuous and additive. Cauchy's functional theorem then implies

\[\psi(x) = \psi(1)x = ng(1/n) = H_n, \]

and $\psi(x) = H_nx$, 
which proves equation~\eqref{eq:scaling}.
\end{proof}

\section{Proof of Main Theorem}\label{sec:proof}
In this section we construct an auxiliary shift function $F$ which will fix the form of the entropy functionals in the last step of the proof following the affine lemma~\ref{lemma:affine}. We prove it can be analytically extended to the whole real line. The hypothesis of incommensurate $\log$ of numbers $b,c$ is then used in order to prove that the shifts on the entropy under this function are dense on the reals.

Let $L_n=\log n>0$ and define the function

\begin{equation}\label{eq:F}
 F(t)=e^t g(e^{-t}),\qquad t\geq0.
\end{equation}
$F$ is continuous, $F(0)=0$, and Eq.~\eqref{eq:limsup} implies $\limsup_{t\to\infty}F(t)=+\infty$. Taking $x= e^{-t}$, and multiplying equation \eqref{eq:scaling} by $e^{t}$ gives us
\begin{equation}\label{eq:shift}
 F(t+L_n)=a_nF(t)+H_n,
\end{equation}

$F$ is not constant on $[L_n,\infty)$, otherwise $a_n=0$, contradicting lemma~\ref{lemma:affine}. Therefore, for $b,c\in\mathbb N$, the slopes $a_b, a_c$ are nonzero. By evaluating

\begin{align*}
f(t+L_b+L_c)
 &=a_cf(t+L_b)+H_c\\
 &=a_bf(t+L_c)+H_b\\
 &=f(t+L_c+L_b).
\end{align*}
and applying \eqref{eq:shift} we obtain
\begin{equation}\label{eq:commute}
 (a_b-1)H_c=(a_c-1)H_b.
\end{equation}

We shall call the map $F(t+s):\Rg \mapsto\mathbb R$ a shift.

\begin{lemma}[Extension of the affine shift laws]\label{lem:extend}
The function $F$ extends uniquely to a continuous function on $\R$ satisfying both identities in Eq.~\eqref{eq:shift} for all real $t$.
\end{lemma}
\begin{proof}

Let $ A(z)=a_bz+H_b$ and $B(z)=a_cz+H_c$.
Since the slopes are nonzero, both maps are invertible. Moreover equation~\eqref{eq:commute} is equivalent to $A\circ B=B\circ A$. For a given real $t$, choose an integer $k\geq0$ such that
\[
t+kL_b\geq0,
\]
and define
\[
\widetilde F(t):=A^{-k}\bigl(F(t+kL_b)\bigr),
\]
where the exponent denotes function composition.
This definition is independent of $k$. Indeed, if $k'\geq k$ is another
admissible choice, applying \eqref{eq:shift} for $n=b$, $k'-k$ times gives
\[
F(t+k'L_b)
=
A^{k'-k}\bigl(F(t+kL_b)\bigr),
\]
and thus
\[
A^{-k'}\bigl(F(t+k'L_b)\bigr)
=
A^{-k}\bigl(F(t+kL_b)\bigr).
\]

For nonnegative $t$, taking $k=0$ gives $\widetilde F(t)=F(t)$, so the new function extends the original one. To prove continuity at a real
number $t_0$, choose $k$ such that
\[
t_0+kL_b>0.
\]
The same $k$ is valid in a neighborhood of $t_0$, and on that neighborhood
$\widetilde F$ is the composition of continuous maps, namely the linear shift, the shift function $F$ and the map $A^{-k}$.
Hence $\widetilde F$ is continuous on $\mathbb R$.
Finally, define
$C_b:=A,\quad C_c:=B$ for compactness. For either $n=b$ or $n=c$, choose $k$ such that $t+kL_b\geq0$. Since
$C_n$ commutes with $A$, we obtain
\[
\begin{aligned}
\widetilde F(t+L_n)
&=A^{-k}\bigl(F(t+kL_b+L_n)\bigr)\\
&=A^{-k}C_n\bigl(F(t+kL_b)\bigr)\\
&=C_nA^{-k}\bigl(F(t+kL_b)\bigr)\\
&=C_n\bigl(\widetilde F(t)\bigr).
\end{aligned}
\]
Thus both affine shift laws \eqref{eq:shift} hold for every real $t$.

Finally, any extension satisfying the shift law for $n=b$ must obey
\[
A^k\bigl(\widetilde F(t)\bigr)=F(t+kL_b),
\]
and therefore
\[
\widetilde F(t)
=
A^{-k}\bigl(F(t+kL_b)\bigr).
\]
Hence the extension is unique.

\end{proof}

The analytic extension of $F$ allow us to work on the whole real line and use the shift function's continuity over such domain. The following standard lemma is used further down in order to constrain the form of $F$.

\begin{lemma}[Density of the two shifts]\label{lem:dense}
If $L_b/L_c$ is irrational, the group $D=\{kL_b+\ell L_c:k,\ell\in\Z\}$ is dense in $\R$.
\end{lemma}
\begin{proof}
This is a standard approximation theorem in number theory and its proof can be found in \cite{hardywright2008}.

\end{proof}

A final lemma on the form of the shift function makes the streamlines the final step of the main Theorem. The full set of assumptions is used.

\begin{lemma}[Two affine shifts]\label{lem:classify}
Under the assumptions of Theorem~\ref{thm:main}, the function $F(t)$ on the whole line $\R$ has the form
\begin{equation}\label{eq:Flinear}
 F(t)=\beta t,\qquad \beta>0,
\end{equation}
or
\begin{equation}\label{eq:Fexp}
 F(t)=\frac{e^{\kappa t}-1}{\alpha},\qquad \kappa>0,\quad\alpha>0.
\end{equation}
\end{lemma}
\begin{proof}
Given $b,c$, note that $H_b,H_c$ cannot both vanish. If that were true, then applying the shift law and its inverse would give $F(kL_b+\ell L_c)=a_b^k a_c^\ell F(0)=0$ for every integer pair. By lemma~\ref{lem:dense} and the continuity of $F$, that would imply $F=0$ everywhere, contradicting the fact that $F$ is non-constant.

Now choose $j\in\{b,c\}$ with $H_j\ne0$ and put $\alpha=(a_j-1)/H_j$. Equation~\eqref{eq:commute} implies
\begin{equation}\label{eq:alpha}
 a_n=1+\alpha H_n\quad(n=b,c).
\end{equation}
\begin{itemize}
    \item If $\alpha=0$, then $a_b=a_c=1$. By applying \eqref{eq:shift} consecutively, we obtain
    \begin{equation*}
    \begin{aligned}
    F(t+d)&=F(t)+kH_b+\ell H_c\\
          &=F(t)+F(d)
    \end{aligned}
    \quad(d=kL_b+\ell L_c\in D).
    \end{equation*}

    Given $u\in\mathbb R$, choose a sequence $d_m\in D$ tending to $u$. Continuity at $t+u$ and $u$ gives $F(t+u)=F(t)+F(u)$, and by Cauchy's functional theorem we have $F(t)=F(1)t$; a direct check gives $F(-t)=-F(t)$. By setting $\beta:=F(1)$, we note that $\limsup_{t\rightarrow\infty}F(t)=+\infty$, and thus $\beta>0$, as claimed.
    
    \item In the case where $\alpha\ne0$, define $U(t)=1+\alpha F(t)$.  We have $U(0)=1$ and equation~\eqref{eq:alpha} gives

    \[ U(t+L_n)=a_n U(t)\quad(n=b,c).\]

    By noting that the function $U(t)$ is continuous, has the above shift property and that $U(0)=1$, we can follow the same argument of continuity + density of the group $D$ to obtain that $U(t)>0$ everywhere and thus the function is strictly positive. As $U(0)=1$, we obtain

    \[a_n = a_n U(0) = U(L_n)>0, \quad (n=b,c),\]

    Consequently the function defined by $V(t):=\log U(t)$ is continuous, $V(0)=0$, and

    \[ V(t+L_n)=V(t)+\log a_n=V(t)+V(L_n).\]

    We once again have a continuous additive function and apply Cauchy's theorem with $V(t) = \kappa t$, $\beta>0$, which gives us
    \[F(t) = \frac{U(t)-1}{\alpha}  = \frac{e^{\kappa t}-1}{\alpha}, \]
    as in Eq.~\eqref{eq:Fexp}.
    Furthermore if $\kappa=0$, $F=0$ and if $\kappa<0$, $F$ is bounded on $[0,\infty)$, both imply a contradiction. For $\kappa>0$, the positive infinite limit superior of $F(t)$ then requires $\alpha>0$.
\end{itemize}
\end{proof}

\subsection{Final step and proof of corollary.}
Once the main lemmas are set, the argument is straightforward and relies on the functional form of the shift function obtained in the previous section. We also establish the uniqueness of the parameters and the necessity of the hypothesis. We then provide a short proof of corollary~\ref{cor:strong}.
\begin{proof}[Proof of Theorem~\ref{thm:main}]
For $0<x\leq1$, we have, using lemma~\ref{lem:classify} and equation~\eqref{eq:F}
\begin{itemize}
    \item \textbf{The Boltzmann-Gibbs branch}: $g(x)=-\beta x\log x$, with $\beta>0$ for $\alpha=0$.
    \item \textbf{The Tsallis branch}: $g(x)=\frac{x^{1-\kappa}-x}{\alpha}$, with $\kappa>0$ and $\alpha>0$.
\end{itemize}
To prove this classification extends continuously to Eq.~\eqref{eq:family}, define $q=1-\kappa$ as in the theorem statement. Note that if  $1-\kappa=0$, its limit at zero is $1/\alpha\ne0$; if $1-\kappa<0$, it diverges. Continuity at zero therefore requires $q=1-\kappa>0$. Since $\kappa>0$, $q<1$. With $\beta=(1-q)/\alpha>0$, Eq.~\eqref{eq:family} is valid on the interval $[0,1]$.

The parameters are unique. For $q<1$, $g(x)/x^q\to\beta/(1-q)>0$. A different power exponent makes this ratio tend to zero or infinity, while a Boltzmann-Gibbs generator gives zero. Equal power exponents require equal coefficients. In the Shannon branch, evaluation at any $x\in(0,1)$ determines $\beta$.

Conversely, consider the two families obtained above. In the Tsallis
case,
\[
g(x)=\beta\frac{x^q-x}{1-q},
\qquad 0<q<1,\qquad \beta>0,
\]
whereas in the Boltzmann-Gibbs case,
\[
g(x)=-\beta x\log x,
\qquad \beta>0,
\]
with the convention $0\log 0=0$. Both generators are continuous on
$[0,1]$ and satisfy
\[
g(0)=g(1)=0.
\]
They are also nonnegative. Indeed, if $0<q<1$, then $x^q\geq x$ for
$0\leq x\leq1$, while in the Boltzmann-Gibbs case $\log x\leq0$ for
$0<x\leq1$.

To show the additive properties, we first consider the Tsallis case. Define
\[
\lambda:=\frac{1-q}{\beta}>0.
\]
Since
\[
\lambda g(x)=x^q-x,
\]
for every probability vector $p=(p_1,\ldots,p_N)$ we have
\begin{align}
1+\lambda S_g(p)
&=1+\sum_{i=1}^N\bigl(p_i^q-p_i\bigr) \notag\\
&=1+\sum_{i=1}^N p_i^q-\sum_{i=1}^N p_i \notag\\
&=\sum_{i=1}^N p_i^q,
\label{eq:multipower}
\end{align}
where we used $\sum_i p_i=1$.

Now let $p=(p_i)_{i=1}^N$ and $r=(r_j)_{j=1}^M$ be two probability
vectors. Their product distribution has entries $p_i r_j$. Applying
Eq.~\eqref{eq:multipower} to this product gives
\begin{align*}
1+\lambda S_g(p\otimes r)
&=\sum_{i=1}^N\sum_{j=1}^M(p_i r_j)^q\\
&=\sum_{i=1}^N\sum_{j=1}^M p_i^q r_j^q\\
&=\left(\sum_{i=1}^N p_i^q\right)
  \left(\sum_{j=1}^M r_j^q\right)\\
&=\bigl(1+\lambda S_g(p)\bigr)
  \bigl(1+\lambda S_g(r)\bigr),
\end{align*}
which directly implies
\[
S_g(p\otimes r)
=
S_g(p)+S_g(r)+\lambda S_g(p)S_g(r),
\]
which is Eq.~\eqref{eq:law} in the Tsallis case.

For the Boltzmann-Gibbs generator, first suppose that $x,y>0$. Then
\begin{align*}
g(xy)
&=-\beta xy\log(xy)\\
&=-\beta xy\log x-\beta xy\log y\\
&=y\,g(x)+x\,g(y).
\end{align*}
Because $x\log x\to0$ as $x\downarrow0$, both sides extend continuously
to $x=0$ or $y=0$. Thus the identity holds for every $x,y\in[0,1]$.
Consequently,
\begin{align*}
S_g(p\otimes r)
&=\sum_{i=1}^N\sum_{j=1}^M g(p_i r_j)\\
&=\sum_{i=1}^N\sum_{j=1}^M
  \bigl(r_jg(p_i)+p_i g(r_j)\bigr)\\
&=\left(\sum_{j=1}^M r_j\right)
  \left(\sum_{i=1}^N g(p_i)\right)\\
&\quad +\left(\sum_{i=1}^N p_i\right)
  \left(\sum_{j=1}^M g(r_j)\right)\\
&=S_g(p)+S_g(r).
\end{align*}
This is Eq.~\eqref{eq:law} in the Shannon case.

In particular, both families satisfy the uniform-probe identities. Let
\[
u_n=\left(\frac1n,\ldots,\frac1n\right)
\]
and define
\[
H_n:=S_g(u_n)=n g(1/n).
\]
Direct calculation gives
\begin{equation}\label{eq:H}
H_n=
\begin{cases}
\displaystyle
\beta\frac{n^{1-q}-1}{1-q},
&0<q<1,\\[8pt]
\beta\log n,
&q=1.
\end{cases}
\end{equation}
Therefore the corresponding response functions may be written explicitly
as
\[
T_n(s)=
\begin{cases}
s+H_n+\lambda sH_n,
&0<q<1,\\
s+H_n,
&q=1.
\end{cases}
\]
Thus $S_g(p\otimes u_n)$ depends only on $S_g(p)$ for every integer
$n\geq2$.

It remains to identify the attainable entropy range. Since $g\geq0$ on
$[0,1]$, every entropy value is nonnegative, and hence
\[
\mathcal R_g\subseteq[0,\infty).
\]
On the other hand, the deterministic vector $(1)$ has entropy zero.
Applying Lemma~\ref{lem:ray} to this vector shows that every prescribed
value $s\geq0$ is attained by some finite refinement. Therefore
\[
[0,\infty)\subseteq\mathcal R_g,
\]
and consequently
\[
\mathcal R_g=[0,\infty).
\]

Finally, the composition law is unique on
$\mathcal R_g\times\mathcal R_g$. Indeed, given arbitrary
$s,t\in\mathcal R_g$, choose probability vectors $p$ and $r$ such that
\[
S_g(p)=s,
\qquad
S_g(r)=t.
\]
The calculations above then force
\[
S_g(p\otimes r)=
\begin{cases}
s+t+\lambda st,
&0<q<1,\\
s+t,
&q=1.
\end{cases}
\]
Hence any composition law compatible with independent products must
agree with these formulas at every pair $(s,t)\in\mathcal R_g^2$, establishing uniqueness.

\end{proof}

\begin{proof}[Proof of Corollary~\ref{cor:strong}]

Suppose first that $S_g$ is strongly composable. Thus there exists a
single function $\Phi$ 
such that
$S_g(p\otimes r)=\Phi\bigl(S_g(p),S_g(r)\bigr)$
for every pair of finite probability vectors $p$ and $r$. 
For each integer $n\geq2$, we have
$H_n:=S_g(u_n)=n g(1/n)$. By defining
\[
T_n(s):=\Phi(s,H_n),
\qquad s\in\mathcal R_g,
\]
we have for every probability vector $p$,
\begin{align*}
S_g(p\otimes u_n)
&=\Phi\bigl(S_g(p),S_g(u_n)\bigr)\\
&=\Phi\bigl(S_g(p),H_n\bigr)\\
&=T_n\bigl(S_g(p)\bigr).
\end{align*}
Therefore strong composability implies uniform-probe dependence at
every integer size $n\geq2$. In particular, it holds at the two sizes $n=b,c$,$b=2$,$c=3$, with $\log b/\log c\notin\mathbb Q$

The endpoint assumption of the corollary is
\[
\limsup_{x\downarrow0}\frac{g(x)}{x}=+\infty.
\]
By Lemma~\ref{lem:ray}, this condition is equivalent, for a continuous
endpoint-normalized generator, to the unboundedness of $S_g$ over
finite probability vectors. Thus all the hypotheses of the two-scale
characterization theorem are satisfied: the generator is continuous
and normalized, its trace-form entropy is unbounded above, and
uniform-probe dependence holds at the two incommensurate sizes $2$ and
$3$. The theorem therefore implies that there exist unique parameters
$q\in(0,1]$ and $\beta>0$ such that
\[
g(x)=
\begin{cases}
\displaystyle
\beta\frac{x^q-x}{1-q},
&0<q<1,\\[8pt]
-\beta x\log x,
&q=1.
\end{cases}
\]

Thus the main theorem directly proves the converse. 

\end{proof}

\section{Discussion of assumptions and edge cases }\label{sec:boundary}

The  examples constructed in this section clarify the limits of the characterization and the necessities of the main theorem. In the first part we explicitly construct a continuous generator that satisfies condition \eqref{def:probe} for a single $b$ and violates the theorem. The generator is also shown to satisfy concavity and positivity. We also show that if the uniform probe condition is satisfied for any two integers $n,m$ such that
$\log m/\log n\in\mathbb Q$, one can also construct violations of the theorem. The result explicitly shows that the condition \eqref{def:probe} for $b,c$ such that $\log b/\log c\notin\mathbb Q$  is strictly necessary for the result to hold.  In the second part we show that the entropy families $\Tq$ are rigid under continuous normalized perturbations, that is, perturbations either vanish or violate the conditions of the theorem. As a last example, we show that continuity at the origin is also unavoidable

\subsection{A single uniform probe allows a periodic generator}
\begin{proposition}[One-probe generator]\label{prop:single}
Fix $b\geq2$, $0<q<1$, and $0<\varepsilon<1$. Define
\begin{equation}\label{eq:oscillatory}
 g(x)=x^q[1+\varepsilon\sin(2\pi\log_b x)]-x\quad(x>0),\qquad g(0)=0.
\end{equation}
This generator is continuous, normalized, and unbounded in the sense of Theorem~\ref{thm:main}. It has uniform-probe dependence at every size $b^k$, $k\geq1$, but is not of Boltzmann or Tsallis form. It can be chosen strictly concave and strictly positive on $(0,1)$.
\end{proposition}
\begin{proof}
The function inside brackets in \eqref{eq:oscillatory} is bounded between $1-\varepsilon$ and $1+\varepsilon$, which implies continuity at zero and $g(x)/x\to+\infty$, and also $g(0)=g(1)=0$. Direct evaluation and peridoticity of the $\sin$ function gives the identity
\[
 b g(x/b)=b^{1-q}g(x)+(b^{1-q}-1)x.
\]
Its sum over a probability vector gives $T_b(z)=b^{1-q}z+b^{1-q}-1$, and iteration on $z$ spans all powers of $b$.

The ratio $g(x)/x^q$ stays bounded and away from zero near zero but has no limit as $x\downarrow$ , as the function oscillates between $1+\varepsilon$ and $1-\varepsilon$. Thus the generator doesn't fall within the Tsallis or Boltzmann-Gibbs family even as $x\downarrow0$, as their limit is well-defined or unbounded.

For strict concavity let $\omega=2\pi/\log b$. Direct differentiation on $(0,1)$ yields
\begin{align*}
g''(x)=x^{q-2}\bigl[&q(q-1)\\
 &+\varepsilon\bigl(q(q-1)-\omega^2\bigr)
   \sin(\omega\log x)\\
 &+\varepsilon\omega(2q-1)
   \cos(\omega\log x)\bigr].
\end{align*}
Applying the Cauchy-Schwarz inequality to the factors containing $\sin$ and $\cos$ we find that the term inside brackets in the expansion is negative if and only if
\begin{equation}\label{eq:eps}
 0<\varepsilon<\min\left\{1,
 \frac{q(1-q)}{\sqrt{(q(q-1)-\omega^2)^2+\omega^2(2q-1)^2}}\right\},
\end{equation}
and since $x^{q-2}$ is strictly positive in the interval, the continuous extension to the whole interval ($g(0)=0$) is strictly concave on $[0,1]$, and its zero endpoint values imply $g(x)>0$ in the interior.
\end{proof}

Periodicity on a log scale is a consequence of discrete scale invariance of functionals \cite{sornette1998}. In the above case it shows that uniform probe dependence on a single integer is possible, although it doesn't require unboundedness. Thus two is the minimal number of fixed uniform probe functions for a full characterization of the entropy families. The following corollary shows that incommensurability is also necessary.

\begin{corollary}[Commensurate probe families]\label{cor:commensurate}
Let $n_1,\ldots,n_k\geq2$ be integers for which there exist $h>0$ and positive integers $m_j$ with $\log n_j=m_jh$. There are continuous normalized, unbounded, strictly concave generators not in Eq.~\eqref{eq:family} that satisfy uniform-probe dependence for every $n_j$. In particular, irrationality of $\log b/\log c$ is necessary for a two-size characterization valid throughout the stated generator class.
\end{corollary}
\begin{proof}
In Eq.~\eqref{eq:oscillatory}, replace $2\pi\log_b x$ by $2\pi\log x/h$ and choose $\varepsilon>0$ satisfying Eq.~\eqref{eq:eps} with $\omega=2\pi/h$. Shifting $\log x$ by $-\log n_j=-m_jh$ doesn't change the value of the function, so
\[
n_jg(x/n_j)=n_j^{1-q}g(x)+(n_j^{1-q}-1)x.
\]
Summation gives the required response function for every $j$. The bounded oscillation and strict-concavity arguments of Proposition~\ref{prop:single} can be directly applied in this case. If $\log b/\log c=u/v$ for positive integers $u,v$, take $h=(\log b)/u=(\log c)/v$, showing the ratios are commensurate.
\end{proof}

\subsection{Rigidity under perturbations}
\begin{corollary}\label{cor:rigidity}
Let $0<q<1$ and $g=\Tq+h$ be continuous and normalized, with $h(x)=o(x^q)$ as $x\downarrow0$. If $g$ satisfies the two-probe assumption, then $h=0$ on $[0,1]$.
\end{corollary}
\begin{proof}
The asymptotic $g(x)/x^q\to1/(1-q)>0$ implies
Eq.~\eqref{eq:limsup}. Apply Theorem~\ref{thm:main} to $g$. If $g$ is
of the Boltzmann--Gibbs form, then
\[
    \lim_{x\downarrow0}\frac{g(x)}{x^q}=0,
\]
which contradicts $g(x)/x^q\to1/(1-q)>0$; thus $g$ is of the Tsallis
form. If the exponent of $g(x)$ is $\sigma$, then $\sigma<q$ gives
$g(x)/x^q\to+\infty$ as $x\downarrow0$, while $\sigma>q$ gives
$g(x)/x^q\to0$. Thus $\sigma=q$. To show that $h=0$, we note that
$\beta=1$ from
\[
    \frac{\beta\Tq(x)}{x^q}\longrightarrow\frac{1}{1-q},
\]
and thus $g=\Tq$ on the whole interval. Since $g=\Tq+h$, it follows
that $h=0$ on $[0,1]$.
\end{proof}

Thus the theorem is rigid under asymptotically perturbations with exponent smaller than $q$. There are no generators that approach the $\Tq$ form asymptotically and also satisfy the theorem's assumptions.

\subsection{Continuity at the origin}
Consider the generator
\begin{equation}\label{eq:support}
 g_0(0)=0,\qquad g_0(x)=1-x\quad(0<x\leq1),
\end{equation}
which is continuous on $(0,1]$, is Borel measurable on $[0,1]$, normalized, and has $g_0(x)/x\to+\infty$, however is discontinuous at the origin. If $K(p)$ denotes the number of positive entries $p_j$ of $p$, then $S_{g_0}(p)=K(p)-1$. Since $
K(p\otimes r)=K(p)K(r).
$, we have
\[
 S_{g_0}(p\otimes r)=S_{g_0}(p)+S_{g_0}(r)+S_{g_0}(p)S_{g_0}(r),
\]
which shows that $S_g$ is strongly composable while $g$ is not continuous at the origin.
Thus even full composability with a polynomial generator does not replace continuity at zero as a condition. Note that the attainable range $\Rg$ is discrete, so the refinement argument of lemma~\ref{lem:ray} fails. This example is also the pointwise $q\downarrow0$ limit of $(x^q-x)/(1-q)$, with the value at zero held fixed. It identifies the excluded boundary rather than a new entropy family.

\section{Characterization of generalized entropies}
\label{sec:generalized_entropies}
A direct consequence of theorem~\ref{thm:main} is the characterization of the functional form of generalized entropies, as defined in \cite{enciso2017}, under similar weak assumptions. The theorem 

\begin{theorem}[Characterization of Generalized Entropies]
\label{thm:generalized}

Given the functionals
\begin{equation}
A_h[p] := \sum_i h(p_i)\,\qquad S_h[p] = G(A_h[p]),
\end{equation}
assume that $h\in C([0,1])$, that $h(0)=0$, and that $A_h$ is
unbounded above over finite probability vectors. Write
$$
\mathcal I_h:=\{A_h(p):p\in\Delta\},
\qquad d:=h(1).
$$
Suppose that $G$ is injective on $\mathcal I_h$ and satisfies $G(d)=0$.
Let $b,c\geq2$ satisfy
$$
\frac{\log b}{\log c}\notin\mathbb Q,
$$
and assume that $S_h$ has uniform-probe dependence at both sizes $b$
and $c$.

Then there are unique $q\in(0,1]$ and $\beta>0$ such that, with
$d=h(1)$, exactly one of the following holds.

\begin{enumerate}[label=\textup{(\Roman*)}]
\item If $q=1$, then
\begin{equation}\label{eq:log-h}
h(x)=dx-\beta x\log x.
\end{equation}

\item If $0<q<1$, then
\begin{equation}\label{eq:power-h-centered}
h(x)=dx+\beta\frac{x^q-x}{1-q}.
\end{equation}
Equivalently,
\begin{equation}\label{eq:power-h}
h(x)=a x+B x^q,
\qquad
B=\frac{\beta}{1-q}>0,
\qquad
a=d-B.
\end{equation}
\end{enumerate}

Moreover, $S_h$ is fully strongly composable. On its attainable range,
its unique composition law is
\begin{equation}\label{eq:outer-law}
\Phi(u,v)=G\bigl(\mathcal B_d(J(u),J(v))\bigr),
\end{equation}
where
\begin{equation}\label{eq:inner-law}
\mathcal B_d(x,y)=
\begin{cases}
x+y-d, & q=1,\\[3pt]
x+y-d+\dfrac{1-q}{\beta}(x-d)(y-d), & 0<q<1,
\end{cases}
\end{equation}
and $J$ is the inverse of the restriction $G|_{\mathcal I_h}$ onto
its image.

Conversely, either form \eqref{eq:log-h} or
\eqref{eq:power-h-centered} has uniform-probe dependence at every size
and is strongly composable after any outer map that is injective on
$\mathcal I_h$.
\end{theorem}

\begin{proof}
Let
$$
\mathcal I_h:=\{A_h(p):p\in\Delta\}
$$
be the attainable range of $A_h$, and let
$$
\mathcal R_h
:=
\{S_h(p):p\in\Delta\}
=
G(\mathcal I_h)
$$
be the attainable range of $S_h$.

By assumption, $G$ is injective on $\mathcal I_h$. Therefore the
restriction
$$
G|_{\mathcal I_h}:
\mathcal I_h\longrightarrow\mathcal R_h
$$
has an inverse. Denote this inverse by
$$
J:\mathcal R_h\longrightarrow\mathcal I_h.
$$
Thus
\begin{equation}
J(G(z))=z
\qquad
\text{for every }z\in\mathcal I_h.
\label{eq:restricted-inverse}
\end{equation}
No inverse of $G$ outside $\mathcal I_h$ is required.

Set
$$
d:=h(1)
$$
and define
\begin{equation}
f(x):=h(x)-dx,
\qquad
S_f(p):=\sum_i f(p_i).
\label{eq:nontrace-f-definition}
\end{equation}
The function $f$ is continuous because $h$ is continuous. Moreover,
since $h(0)=0$ and $d=h(1)$, we have $f(0)=f(1)=0$. We also have
\begin{equation}
A_h(p)=d+S_f(p).
\label{eq:inner-shift}
\end{equation}
Thus $A_h$ and $S_f$ differ only by the constant $d$. In particular,
$S_f$ is unbounded above if and only if $A_h$ is unbounded above.

Define the attainable range of $S_f$ by
$$
\mathcal R_f:=\{S_f(p):p\in\Delta\}.
$$
Equation~\eqref{eq:inner-shift} implies
\begin{equation}
\mathcal R_f
=
\mathcal I_h-d
:=
\{z-d:z\in\mathcal I_h\}.
\label{eq:f-range}
\end{equation}

We now show that the two uniform-probe identities for $S_h$ imply two
uniform-probe identities for $S_f$.

For each $n\in\{b,c\}$, the hypothesis provides a function
$$
Q_n:\mathcal R_h\longrightarrow\mathcal R_h
$$
such that
\begin{equation}
S_h(p\otimes u_n)
=
Q_n\bigl(S_h(p)\bigr).
\label{eq:outer-probe-assumption}
\end{equation}

For $n\in\{b,c\}$, define
\begin{equation}
\widehat T_n(s)
:=
J\left(Q_n\bigl(G(d+s)\bigr)\right)-d,
\qquad
s\in\mathcal R_f.
\label{eq:response-for-f}
\end{equation}

To show $\widehat T_n$ is well defined, if
$s\in\mathcal R_f$, then equation~\eqref{eq:f-range} gives
$$
d+s\in\mathcal I_h.
$$
Consequently,
$$
G(d+s)\in\mathcal R_h.
$$
The function $Q_n$ takes values in $\mathcal R_h$, which is the domain
of $J$. Hence
$$
J\left(Q_n\bigl(G(d+s)\bigr)\right)\in\mathcal I_h.
$$
Subtracting $d$ gives an element of
$$
\mathcal I_h-d=\mathcal R_f.
$$
Therefore,
$$
\widehat T_n:
\mathcal R_f\longrightarrow\mathcal R_f
$$
is well defined.

For every probability vector $p$ and every $n\in\{b,c\}$, we have
\begin{align}
\widehat T_n(S_f(p))
&=
J\left(
Q_n\bigl(G(d+S_f(p))\bigr)
\right)-d
\notag\\
&=
J\left(
Q_n\bigl(G(A_h(p))\bigr)
\right)-d
\notag\\
&=
J\left(
Q_n\bigl(S_h(p)\bigr)
\right)-d
\notag\\
&=
J\left(
S_h(p\otimes u_n)
\right)-d
\notag\\
&=
J\left(
G(A_h(p\otimes u_n))
\right)-d
\notag\\
&=
A_h(p\otimes u_n)-d
\notag\\
&=
S_f(p\otimes u_n).
\label{eq:response-calculation}
\end{align}
The second and last equalities use
equation~\eqref{eq:inner-shift}. The fourth equality uses the
uniform-probe identity~\eqref{eq:outer-probe-assumption}. The
penultimate equality uses equation~\eqref{eq:restricted-inverse} at the
attained value
$$
A_h(p\otimes u_n)\in\mathcal I_h.
$$

From the refinement property and ~\eqref{eq:response-calculation}
we obtain
\begin{equation}
n\sum_i f(p_i/n)
=
\widehat T_n\left(\sum_i f(p_i)\right),
\qquad
n=b,c.
\label{eq:f-two-probe-law}
\end{equation}

Therefore the function $f$ satisfies all the hypotheses of
Theorem~\ref{thm:main}.
Applying Theorem~\ref{thm:main}, there exist unique parameters
$0<q\leq1$ and $\beta>0$ such that
\begin{equation}
f(x)=\beta T_q(x),
\label{eq:f-classification}
\end{equation}

Since $h(x)=dx+f(x)$, equation~\eqref{eq:f-classification} gives
\begin{equation}
h(x)=dx+\beta T_q(x),
\label{eq:nontrace-generator-classification}
\end{equation}
which was the desired result.

Theorem~\ref{thm:main} also gives
\begin{equation}
S_f(p\otimes r)
=
S_f(p)+S_f(r)
+\frac{1-q}{\beta}S_f(p)S_f(r).
\label{eq:f-product-law}
\end{equation}
Writing $x:=A_h(p)$ and $y:=A_h(r)$,
equation~\eqref{eq:inner-shift} gives $S_f(p)=x-d$ and
$S_f(r)=y-d$.
Therefore
\begin{equation}
A_h(p\otimes r)
=
x+y-d+\frac{1-q}{\beta}(x-d)(y-d),
\end{equation}
and if we define the function
$$
\mathcal B_d(x,y)
:=
x+y-d+\frac{1-q}{\beta}(x-d)(y-d),
$$
we show that
\begin{equation}\label{eq:Ah-product-law}
A_h(p\otimes r)
=
\mathcal B_d\bigl(A_h(p),A_h(r)\bigr).
\end{equation}

To prove strong composability, note that since
$J(S_h(p))=A_h(p)$,
by applying $G$ to equation~\eqref{eq:Ah-product-law} we obtain
$$
S_h(p\otimes r)
=
\Phi\bigl(S_h(p),S_h(r)\bigr),
$$
where
$$
\Phi(u,v)
:=
G\left(\mathcal B_d(J(u),J(v))\right),
\qquad
u,v\in\mathcal R_h.
$$
Hence $S_h$ is strongly composable.

To prove uniqueness, take arbitrary $u,v\in\mathcal R_h$ and choose
probability vectors $p,r$ satisfying $S_h(p)=u$ and $S_h(r)=v$.
Every composition law must then assign to $(u,v)$ the value
$S_h(p\otimes r)$, so it must agree with $\Phi$ throughout
$\mathcal R_h\times\mathcal R_h$.

Conversely, suppose that
$$
h(x)=dx+\beta T_q(x).
$$
If $q=1$, then
$$
h(x)=dx-\beta x\log x,
$$
and the usual Boltzmann--Gibbs product calculation gives
$$
A_h(p\otimes r)
=
A_h(p)+A_h(r)-d.
$$
This is equation~\eqref{eq:Ah-product-law} because
$(1-q)/\beta=0$.

If $0<q<1$, then
$$
h(x)
=
dx+\beta\frac{x^q-x}{1-q},
$$
so
$$
1+\frac{1-q}{\beta}\bigl(A_h(p)-d\bigr)
=
\sum_i p_i^q.
$$
Since
$$
\sum_{i,j}(p_i r_j)^q
=
\left(\sum_i p_i^q\right)
\left(\sum_j r_j^q\right),
$$
the same identity applied to $p$, $r$, and $p\otimes r$ gives
\begin{align*}
A_h(p\otimes r)
&=A_h(p)+A_h(r)-d\\
&\quad+\frac{1-q}{\beta}
\bigl(A_h(p)-d\bigr)
\bigl(A_h(r)-d\bigr).
\end{align*}
Thus equation~\eqref{eq:Ah-product-law} also holds when $0<q<1$.

Applying $G$ proves strong composability in both cases. Uniform-probe
dependence follows by taking $r=u_n$. Explicitly, for every $n\geq2$,
define
$$
Q_n(u):=\Phi\bigl(u,S_h(u_n)\bigr).
$$
Then
$$
S_h(p\otimes u_n)
=
Q_n\bigl(S_h(p)\bigr)
$$
for every probability vector $p$.
\end{proof}

\begin{corollary}[Additivity selects Shannon or Rényi]
\label{cor:additive-nontrace}
Under the hypotheses of Theorem~\ref{thm:generalized}, suppose in
addition that $G$ is continuous on $\mathcal I_h$ and that
\[
  S_h(p\otimes r)
  =S_h(p)+\S_h(r).
\]
If $q=1$, then $S_h$ is a nonzero constant multiple of
Boltzmann--Gibbs entropy.  If $0<q<1$, then there is a nonzero constant
$\kappa$ such that
\begin{equation}
   S_h(p)
  =\kappa\log\!\left(\sum_i p_i^q\right).
  \label{eq:renyi-up-to-scale}
\end{equation}
The conventional R\'enyi normalization is $\kappa=(1-q)^{-1}$.
\end{corollary}

\begin{proof}
For $q=1$, the centered inner functional ranges over $[0,\infty)$ and is
additive.  Hence the continuous function $s\mapsto G(d+\beta s)$ satisfies
the Cauchy equation on $[0,\infty)$ and is linear.

For $0<q<1$, put $\lambda=(1-q)/\beta$ and define
\[
  K(v):=G\!\left(d+\frac{v-1}{\lambda}\right),
  \qquad v\geq1.
\]
The multiplicativity of $\sum_i p_i^q$ and the assumed additivity give
$K(uv)=K(u)+K(v)$.  Therefore $t\mapsto K(e^t)$ is a continuous additive
function on $[0,\infty)$, so $K(v)=\kappa\log v$.  Injectivity of $G$
implies $\kappa\neq0$, proving \eqref{eq:renyi-up-to-scale}.
\end{proof}

The upper unboundedness assumption excludes the $q>1$ Tsallis branch: its trace sum is bounded above by $\beta/(q-1)$. Classifying the bounded regime under two uniform probes is a separate problem.


\section{Discussion}
\label{sec:discussion}
In this work we have proven that unbounded entropies with continuous normalized generators satisfying uniform-probe dependence on two scales are necessarily of the Tsallis or Botlzmann--Gibbs form. This uniform-probe condition, which characterizes the composability of an entropy functional by evaluating its dependence on an uniform vector $u_n$ is weaker than strong composability and stronger than weak composability. Its extension to generalized entropies in the sense of Enciso-Tempesta is also established, as are the necessities of each of the assumptions.
The main theorem ~\ref{thm:main} identifies how much of a composition law must be assumed to determine the entropy generator. For the unbounded trace-form class considered here, the requirement is that equal input entropies remain equal after either of two uniform refinements. Independent subdivisions force each response to be affine. In logarithmic probability coordinates, the two refinement steps generate a dense subgroup of translations, and continuity then determines the generator. The resulting entropy composes under arbitrary independent products.

To assess the theorem's hypotheses and limitations, we construct counterexamples by assuming uniform probe dependence on a single scale and finding a log-periodic generator in \ref{prop:single}.  A strictly concave generator with a log-periodic modulation can reproduce the Tsallis response at one size and at all powers of that size, but fail strong composability, as shown in \ref{cor:commensurate}. Even exact knowledge of those commensurate response laws is therefore insufficient. A multiplicatively independent size removes the ambiguity.

The mathematical techniques and results used in the theorem demonstration are mainly topological and functional in nature, as our aim was to make no prior differentiability assumption on the generators or entropy functionals. Cauchy's functional lemma and the property that the group of pairs of incommensurable numbers is dense in $\mathbb R$, classic results, show that continuity is sufficient to derive the fundamental properties of entropy generators. With such techniques we were able to weaken the hypotheses needed to characterize entropy functionals in the literature.

Our result was obtained with the aid of agentic AI, which was used for reasoning, exploring and formalizing mathematical statements that aided in the full demonstration of the lemmas needed to arrive at the theorem. The result is a formal mathematical proof machine-verifiable in {\texttt lean} and validated within the pipeline. The proof can be audited and validated by anyone in the {\texttt git} page provided. The original mathematical strategies and methods were all originally proposed by the authors and only then either validated, rejected and/or formalized by the agentic AI pipeline. The pipeline built can easily accommodate different types of hypothesis and mathematical statements and shows the flexibility and power of such method for mathematical physics.

Our work shows the capability of AI-assisted theorem discovery and formalization and its particular use in the field of Statistical Mechanics. Full characterization results for entropy functionals in the same vein of the one found in this paper, and extensions for systems under different constraints or under hypotheses such as non-independence or non identically distributed variables could potentially be explored and formalized in a similar manner, under the scheme and pipeline developed in this work.

\paragraph{Data, code and AI use.}
The analytic proof is given in this article. The
\href{https://iadev.cbpf.br/debom/agentic-entropy-theorems}{CBPF GitLab
repository} provides the pipeline source, campaign protocols and
standalone Lean project. Its \path{verify.sh} script checks both
directions of Theorem~\ref{thm:main} and their formal dependencies
without calling a language model. The supplement identifies the
audited source revision and documents the code audit, offline probes
and targeted tests. The campaign counts and model identifiers refer
to the historical runs described in Sec.~\ref{app:reproduction};
the reviewed release does not contain complete run logs or transcripts
of the interactive derivation.
\paragraph{Use of generative AI.}
The agentic AI pipeline constructed the Lean proof of both directions
of the main characterization. The authors registered the theorem and
intermediate lemma statements before the formal proof search and did
not supply the manuscript proof. The agents revised their submissions
in response to Lean diagnotics and reused certified lemmas in later
proofs. Lean checked the resulting proof and its dependencies.

Generative AI also assisted the authors in developing and critiquing
the analytic argument, finding relevant literature, developing
software, and editing and reformulating manuscript text. The authors take full responsibility for
the mathematical claims, their interpretation, and the final content
of the manuscript.
\bibliography{references}

@article{shannon1948,author={Shannon, Claude E.},title={A Mathematical Theory of Communication},journal={Bell System Technical Journal},volume={27},pages={379--423, 623--656},year={1948},doi={10.1002/j.1538-7305.1948.tb01338.x}}

@article{tsallis1988,author={Tsallis, Constantino},title={Possible generalization of {Boltzmann--Gibbs} statistics},journal={Journal of Statistical Physics},volume={52},pages={479--487},year={1988},doi={10.1007/BF01016429}}

@article{hotta1999,author={Hotta, Masahiro and Joichi, Izumi},title={Composability and generalized entropy},journal={Physics Letters A},volume={262},pages={302--309},year={1999},doi={10.1016/S0375-9601(99)00678-7},eprint={cond-mat/9906377},archivePrefix={arXiv}}

@article{abe2001,author={Abe, Sumiyoshi},title={General pseudoadditivity of composable entropy prescribed by the existence of equilibrium},journal={Physical Review E},volume={63},pages={061105},year={2001},doi={10.1103/PhysRevE.63.061105}}

@misc{petersen2007,author={Petersen, Henrik Densing},title={Composability in a certain family of entropies},year={2007},eprint={0705.0739},archivePrefix={arXiv},note={arXiv:0705.0739v2},url={https://arxiv.org/abs/0705.0739}}

@article{enciso2017,author={Enciso, Alberto and Tempesta, Piergiulio},title={Uniqueness and characterization theorems for generalized entropies},journal={Journal of Statistical Mechanics: Theory and Experiment},volume={2017},pages={123101},year={2017},doi={10.1088/1742-5468/aa967f},note={Theorem-level comparison uses arXiv:1702.01336v1}}

@article{nath2006,author={Nath, Prem and Singh, Dhiraj Kumar},title={On a multiplicative type sum form functional equation and its role in information theory},journal={Applications of Mathematics},volume={51},number={5},pages={495--516},year={2006},doi={10.1007/s10492-006-0018-6}}

@article{tempesta2016,author={Tempesta, Piergiulio},title={Beyond the {Shannon--Khinchin} formulation: The composability axiom and the universal-group entropy},journal={Annals of Physics},volume={365},pages={180--197},year={2016},doi={10.1016/j.aop.2015.08.013},note={arXiv:1407.3807}}

@article{sornette1998,author={Sornette, Didier},title={Discrete-scale invariance and complex dimensions},journal={Physics Reports},volume={297},number={5},pages={239--270},year={1998},doi={10.1016/S0370-1573(97)00076-8}}

@article{udrescu2020,author={Udrescu, Silviu-Marian and Tegmark, Max},title={{AI Feynman}: A physics-inspired method for symbolic regression},journal={Science Advances},volume={6},number={16},pages={eaay2631},year={2020},doi={10.1126/sciadv.aay2631}}

@article{romeraparedes2024,author={Romera-Paredes, Bernardino and Barekatain, Mohammad and Novikov, Alexander and Balog, Matej and Kumar, M. Pawan and Dupont, Emilien and Ruiz, Francisco J. R. and Ellenberg, Jordan S. and Wang, Pengming and Fawzi, Omar and Kohli, Pushmeet and Fawzi, Alhussein},title={Mathematical discoveries from program search with large language models},journal={Nature},volume={625},pages={468--475},year={2024},doi={10.1038/s41586-023-06924-6}}

@article{yin2025,author={Yin, Weiguo},title={Exact solution of the frustrated {Potts} model with next-nearest-neighbor interactions in one dimension via {AI} bootstrapping},journal={Physical Review B},volume={112},pages={094424},year={2025},doi={10.1103/y5vc-3t6q},note={arXiv:2503.23758v3}}

@misc{guevara2026,author={Guevara, Alfredo and Lupsasca, Alexandru and Skinner, David and Strominger, Andrew and Weil, Kevin},title={Single-minus gluon tree amplitudes are nonzero},year={2026},eprint={2602.12176},archivePrefix={arXiv},note={arXiv:2602.12176v2},url={https://arxiv.org/abs/2602.12176}}

@misc{zhou2026,author={Zhou, Zihan and Wadekar, Digvijay and Zaldarriaga, Matias},title={How {AI} Agents Discover Scientific Equations: From {Hydrotope} Rediscovery to New Water-Wave Amplitudes},year={2026},eprint={2610.00435},archivePrefix={arXiv},note={Preprint, arXiv:2610.00435v1},url={https://arxiv.org/abs/2610.00435}}

@article{jaynes1957,author={Jaynes, Edwin T.},title={Information Theory and Statistical Mechanics},journal={Physical Review},volume={106},pages={620--630},year={1957},doi={10.1103/PhysRev.106.620}}

@article{hanel2011,author={Hanel, Rudolf and Thurner, Stefan},title={A comprehensive classification of complex statistical systems and an axiomatic derivation of their entropy and distribution functions},journal={EPL},volume={93},pages={20006},year={2011},doi={10.1209/0295-5075/93/20006}}

@article{suyari2004,author={Suyari, Hiroki},title={Generalization of {Shannon--Khinchin} axioms to nonextensive systems and the uniqueness theorem for the nonextensive entropy},journal={IEEE Transactions on Information Theory},volume={50},number={8},pages={1783--1787},year={2004},doi={10.1109/TIT.2004.831749},eprint={math-ph/0205004},archivePrefix={arXiv}}

@misc{ilic2012,author={Ili{\'c}, Velimir M. and Stankovi{\'c}, Miomir S. and Mulali{\'c}, Edin H.},title={Comments on ``Generalization of {Shannon--Khinchin} axioms to nonextensive systems and the uniqueness theorem for the nonextensive entropy''},year={2012},eprint={1211.7097},archivePrefix={arXiv},url={https://arxiv.org/abs/1211.7097}}

@article{somazzi2025,author={Somazzi, Andrea and Garlaschelli, Diego},title={Learn your entropy from informative data: An axiom ensuring the consistent identification of generalized entropies},journal={Physical Review Research},volume={7},pages={033087},year={2025},doi={10.1103/PhysRevResearch.7.033087}}

@article{krenn2016,author={Krenn, Mario and Malik, Mehul and Fickler, Robert and Lapkiewicz, Radek and Zeilinger, Anton},title={Automated Search for New Quantum Experiments},journal={Physical Review Letters},volume={116},pages={090405},year={2016},doi={10.1103/PhysRevLett.116.090405}}

@inproceedings{cranmer2020,author={Cranmer, Miles and Sanchez-Gonzalez, Alvaro and Battaglia, Peter and Xu, Rui and Cranmer, Kyle and Spergel, David and Ho, Shirley},title={Discovering Symbolic Models from Deep Learning with Inductive Biases},booktitle={Advances in Neural Information Processing Systems},volume={33},year={2020},url={https://papers.neurips.cc/paper_files/paper/2020/hash/c9f2f917078bd2db12f23c3b413d9cba-Abstract.html}}

@inproceedings{lample2022,author={Lample, Guillaume and Lachaux, Marie-Anne and Lavril, Thibaut and Martinet, Xavier and Hayat, Amaury and Ebner, Gabriel and Rodriguez, Aur{\'e}lien and Lacroix, Timoth{\'e}e},title={{HyperTree} Proof Search for Neural Theorem Proving},booktitle={Advances in Neural Information Processing Systems},volume={35},year={2022},eprint={2205.11491},archivePrefix={arXiv},url={https://arxiv.org/abs/2205.11491}}

@article{trinh2024,author={Trinh, Trieu H. and Wu, Yuhuai and Le, Quoc V. and He, He and Luong, Thang},title={Solving olympiad geometry without human demonstrations},journal={Nature},volume={625},pages={476--482},year={2024},doi={10.1038/s41586-023-06747-5}}

@misc{brenner2026,author={Brenner, Michael P. and Cohen-Addad, Vincent and Woodruff, David},title={Solving an Open Problem in Theoretical Physics using {AI}-Assisted Discovery},year={2026},eprint={2603.04735},archivePrefix={arXiv},url={https://arxiv.org/abs/2603.04735},note={Preprint; methodological comparison uses version 1, including the interactive refinement stage}}

@book{Kuczma2009,
author="Kuczma, Marek",
editor="Gil{\'a}nyi, Attila",
Title="An Introduction to the Theory of Functional Equations and Inequalities: Cauchy's Equation and Jensen's Inequality",
year="2009",
publisher="Birkh{\"a}user Basel",
address="Basel",
isbn="978-3-7643-8749-5",
doi="10.1007/978-3-7643-8749-5_13",
url="https://doi.org/10.1007/978-3-7643-8749-5_13"
}

@book{hardywright2008,
  author    = {Hardy, G. H. and Wright, E. M.},
  title     = {An Introduction to the Theory of Numbers},
  edition   = {6},
  publisher = {Oxford University Press},
  year      = {2008},
  note      = {Chapter XXIII, Theorems 438--439}
}

@inproceedings{leancopilot2025,
  author    = {Song, Peiyang and Yang, Kaiyu and Anandkumar, Anima},
  title     = {{Lean Copilot}: Large Language Models as Copilots
               for Theorem Proving in Lean},
  booktitle = {Proceedings of the International Conference
               on Neuro-symbolic Systems},
  series    = {Proceedings of Machine Learning Research},
  volume    = {288},
  pages     = {144--169},
  year      = {2025},
  url       = {https://proceedings.mlr.press/v288/song25a.html}
}

@misc{baba2025proveragent,
  author        = {Baba, Kaito and Liu, Chaoran and Kurita, Shuhei
                   and Sannai, Akiyoshi},
  title         = {Prover Agent: An Agent-based Framework for
                   Formal Mathematical Proofs},
  year          = {2025},
  eprint        = {2506.19923},
  archivePrefix = {arXiv},
  url           = {https://arxiv.org/abs/2506.19923}
}

@misc{ma2026oprover,
  author        = {Ma, David and Ma, Kaijing and Guo, Shawn
                   and Shi, Yunfeng and Zhao, Enduo and Shi, Jiajun
                   and Zhang, Zhaoxiang and Cheung, Gavin
                   and Liu, Jiaheng and Wang, Zili},
  title         = {{OProver}: A Unified Framework for Agentic
                   Formal Theorem Proving},
  year          = {2026},
  eprint        = {2605.17283},
  archivePrefix = {arXiv},
  url           = {https://arxiv.org/abs/2605.17283}
}

@inproceedings{leanagent2025,
  author    = {Kumarappan, Adarsh and Tiwari, Mo and Song, Peiyang
               and George, Robert Joseph and Xiao, Chaowei
               and Anandkumar, Anima},
  title     = {{LeanAgent}: Lifelong Learning for Formal
               Theorem Proving},
  booktitle = {International Conference on Learning Representations},
  year      = {2025},
  url       = {https://arxiv.org/abs/2410.06209}
}

@misc{ilin2026,
  author        = {Ilin, Vasily},
  title         = {Semi-Autonomous Formalization of the
                   {Vlasov--Maxwell--Landau} Equilibrium},
  year          = {2026},
  eprint        = {2603.15929},
  archivePrefix = {arXiv},
  url           = {https://arxiv.org/abs/2603.15929}
}
\end{document}